%% file: main.tex
\documentclass[journal,comsoc]{IEEEtran}

\usepackage[T1]{fontenc}
\usepackage{amsmath}
\usepackage[cmintegrals]{newtxmath}
\usepackage{cite}
\usepackage{graphicx}
\usepackage{array}
\usepackage{booktabs}
\usepackage{textcomp}
\usepackage{url}

\begin{document}

\title{Joint Workflow Scheduling and Resource Allocation for  Terahertz-Interconnected
Hybrid Quantum--Classical Data Centers}

\author{Lutong~Zhou, Wen~Zhou,~\IEEEmembership{Member,~IEEE} and Chong~Han,~\IEEEmembership{Senior~Member,~IEEE}
\thanks{Lutong Zhou is with the Terahertz Wireless Communications
Interdisciplinary Research Center (TWC IRC), Shanghai Jiao Tong
University, Shanghai 200240, China (e-mail: zhoulutong@sjtu.edu.cn).} 
\thanks{Wen Zhou is with the State Key Laboratory of Chips and Systems,
the Key Laboratory for Information Science of Electromagnetic Waves,
and the College of Future Information Technology, Fudan University,
Shanghai 200433, China (e-mail: zwen@fudan.edu.cn).}\thanks{Chong Han is with the Terahertz Wireless Communications
Interdisciplinary Research Center (TWC IRC), Cooperative Medianet
Innovation Center (CMIC), and School of Information Science and
Electronic Engineering, Shanghai Jiao Tong University, Shanghai 200240,
China (e-mail: chong.han@sjtu.edu.cn).}}

\maketitle

\begin{abstract}
The development of large-scale quantum computing is driving the integration of quantum processing
units (QPUs) with classical computing resources in future hybrid quantum--classical data centers,
where efficient workflow execution relies on high-capacity and low-latency interconnects. Terahertz
(THz) wireless communication provides a promising pathway for such interconnects owing to its
abundant spectrum resources and flexible short-range connectivity. Nevertheless, existing studies
have attempted to investigate THz interconnect technologies, hybrid quantum--classical resource
management, and measurement allocation from separate perspectives, while the challenges on network-level coupling
among workflow-dependent computing demands, measurement decisions, and shared wireless communication
resources remain insufficiently explored. To address this research gap, a workflow-aware
resource-management framework for THz-interconnected hybrid quantum--classical data centers is developed in this work. The
proposed model captures the interactions among circuit-dependent execution requirements, the number
of measurement shots, workflow evolution, and shared THz resources. Based on this model, a joint optimization problem is formulated to solve for subband allocation, transmit power allocation, and shot
selection. A proximal policy optimization (PPO) scheduler adapts these decisions to current channel and workflow states. Furthermore, a quantum neural
network (QNN) actor is developed, which replaces classical feature encoders and action heads with parameterized
quantum circuits and uses only gate rotation angles as trainable parameters. Numerical results show
that joint adaptation of communication allocation and shot selection with the classical actor
improves the average reward by 19.81\% over fixed-shots scheduling. The quantum actor reduces the
parameter count from 230,545 to 676, i.e., a 99.71\% reduction, while retaining 88.65\% of the
classical policy's average reward performance.
\end{abstract}

\begin{IEEEkeywords}
Hybrid quantum--classical computing, quantum data centers, quantum neural
networks, reinforcement learning, terahertz communications, workflow-aware
resource management.
\end{IEEEkeywords}

\IEEEpeerreviewmaketitle

\section{Introduction}
\label{sec:introduction}

\IEEEPARstart{W}{ith} the continued advancement of quantum computing, quantum processing units
(QPUs) are increasingly being considered as specialized computing resources within heterogeneous
systems comprising conventional CPUs, GPUs, and high-performance computing (HPC) infrastructures\cite{havlicek2019supervised,cerezo2021vqa}. A
broad class of quantum applications follows a hybrid quantum--classical paradigm, in which quantum
circuit execution alternates with classical computation, optimization, and data processing
\cite{peruzzo2014vqe,mcclean2016theory,mcardle2020quantum}.
Recent studies have accordingly investigated how to integrate QPUs into
HPC environments so that hybrid workflows can use quantum hardware for
selected tasks and classical computing resources for the remaining steps
\cite{cranganore2024workflows,beck2024hpc,alexeev2024qcs}.
Classical resources prepare circuits, update parameters, process measurement results, and coordinate
subsequent executions, requiring repeated exchanges of classical data with QPUs. A recent
performance model led by NVIDIA researchers explicitly decomposes hybrid-workflow runtime into
quantum computation, classical computation, and communication costs, showing that communication can
become performance-critical when workflows require sufficiently frequent or latency-sensitive
quantum--classical exchanges \cite{rao2026performance}. As hybrid quantum--classical platforms scale
toward larger quantum-centric data centers integrating multiple QPUs, CPU/GPU clusters, and
concurrent workflows, the interconnect fabric must provide shared capacity, low-latency interactions
when required, and flexible connectivity across heterogeneous resources \cite{alexeev2024qcs}. These
requirements motivate the exploration of high-capacity and reconfigurable interconnect technologies.
Recent data-center studies indicate that higher-frequency wireless links, particularly in the
Terahertz (THz) band, can provide flexible short-range connectivity through abundant bandwidth and
directional, reconfigurable links \cite{ahearne2019datacenter,han2026reconfigurable}, making them a
promising candidate for such environments.

THz wireless communication offers broad spectral resources for high-capacity short-range
transmission \cite{akyildiz2014teranets,jiang2024review}. Its short wavelengths permit compact
high-gain antenna arrays and directional links, creating opportunities for spatial reuse in dense
indoor environments \cite{sarieddeen2021signal,petrov2018lastmeter}. These properties have motivated
studies of THz data-center network integration and congestion relief \cite{ahearne2019datacenter},
channel modeling and blockage-aware beamforming \cite{zhao2026datacenter}, and reconfigurable
architectures accommodating future quantum and chiplet modules\cite{han2026reconfigurable}.The THz band also lies between the microwave frequencies used by
superconducting qubits and the optical frequencies used for fiber
communication. It supports both coherent control of quantum states
and broadband data transmission \cite{cole2001coherent}.
Recent work has proposed THz-mediated microwave-to-optical
quantum transduction as a potential interface between superconducting
quantum processors and optical channels \cite{sahbaz2024terahertz}. At a given cryogenic temperature, THz modes contain fewer thermal
photons on average than lower-frequency microwave modes
\cite{kerr2010thermal,mariantoni2010planck}. Compared with optical
carriers, THz carriers have lower photon energy, so less energy is
deposited at the cold stage per absorbed photon. A recent experimental study demonstrated a
260-GHz wireless cryogenic interconnect for classical data exchange between room-temperature
electronics and a 4-K stage, employing passive detection and low-power backscatter to limit
cold-stage heat loading \cite{wang2025cryo}. Together, these studies provide complementary
foundations: network-level evidence for THz data-center interconnects and hardware-level evidence
for THz operation in cryogenic quantum environments. They motivate the exploration of THz as a
classical system-level interconnect for hybrid quantum--classical computing. Efficient execution of
concurrent hybrid workflows over shared THz links, however, requires communication resources to be
coordinated with computing and measurement demands.

This coordination is complicated by the coupling between workflow decisions and communication
demand. Multiple QPUs compete for spectrum and transmit power, while THz service rates depend on
propagation loss, molecular absorption, fading, and blockage
\cite{han2022channels,jornet2011channel,han2023molecular}. Circuit characteristics determine control
payloads and quantum execution requirements, and repeated measurements can account for a substantial
share of execution costs \cite{gonthier2022measurements}.In contrast to deterministic classical computation, quantum circuit
execution can yield different measurement outcomes with the same circuit and input. A single run is therefore generally
insufficient to estimate the output statistics. The number of measurement shots, namely
the number of repeated circuit executions, affects both QPU execution time and statistical
estimation quality. In our model, the number of shots also affects the amount of measurement data
returned to the host. Increasing the number of shots can improve measurement quality but increase
the time required for quantum execution and result delivery, delaying subsequent workflow steps.
Conversely, the communication cost of a given shot count depends on channel conditions and resources
shared with other workflows. Treating traffic demand as a fixed external input would therefore
overlook the coupling among measurement decisions, quantum execution, and data transmission.

Relevant studies address several aspects of this interaction. Hybrid workflow and HPC integration
research examines orchestration, heterogeneous resources, and the runtime contribution of
communication \cite{cranganore2024workflows,beck2024hpc,alexeev2024qcs,rao2026performance}.
Distributed quantum-computing research also considers QPU capacities, circuit structures, and
inter-QPU communication when allocating and scheduling circuits \cite{bahrani2026resource}, although
its quantum-network constraints differ from classical host--QPU data transfer. THz data-center
studies address network integration and propagation-aware connectivity
\cite{ahearne2019datacenter,zhao2026datacenter,han2026reconfigurable}, while wireless
resource-allocation methods adapt spectrum and power to channel conditions \cite{hu2024thzrl}.
Measurement-frugal and sampling-aware methods adjust shot allocation to reduce estimation and
optimization costs \cite{kubler2020adaptive,sweke2020sgd,sung2020models,zhu2024shots}. Latency-aware
shot allocation already incorporates circuit-switching and communication overhead into
runtime-oriented decisions \cite{ito2023latency}. These lines of work provide complementary
foundations, but they largely optimize computation, communication, and measurement in isolation. In
particular, they do not capture the cross-layer dependency in which shot decisions simultaneously
alter quantum execution demand and network traffic, while time-varying wireless resources determine
when the resulting measurements become available to subsequent workflow stages. Addressing this
dependency requires a model that jointly connects circuit-dependent workloads, wireless resource
sharing, measurement decisions, and workflow evolution.

To address this resource-management problem, we develop a workflow-aware framework for
THz-interconnected hybrid quantum--classical data centers. We consider a classical CPU/GPU/HPC host
communicating with multiple QPUs through THz links carrying classical circuit information,
instructions, and measurement results. A workflow model connects circuit characteristics and shot
counts to quantum execution requirements, communication payloads, and workflow progression, and is
combined with shared THz channel and resource constraints. We formulate a joint optimization problem
for subband allocation, transmit power allocation, and shot selection under a common workflow-level
objective. A policy based on proximal policy optimization (PPO) \cite{schulman2017ppo} makes
sequential decisions using current channel and workflow states. We further develop a quantum neural
network (QNN) actor that replaces classical feature encoders and action heads with modular
parameterized quantum circuits \cite{benedetti2019pqc}. All trainable actor parameters are quantum
gate rotation angles, while fixed preprocessing and output transformations preserve the original
scheduling interfaces. The main contributions are summarized as follows.

\begin{itemize}
\item \textbf{We develop a workflow-aware system model for THz-interconnected hybrid
quantum--classical data centers.} The model characterizes classical data exchanges between a
CPU/GPU/HPC host and multiple QPUs, and connects circuit characteristics to control payloads,
quantum execution requirements, and traffic carrying measurement results. In particular, the model
captures how the number of measurement shots affects both QPU execution workload and the volume of
measurement data returned to the classical host. By incorporating measurement quality, circuit
fidelity, and workflow progression over successive rounds, the model links resource consumption to
useful workflow outcomes. The model captures the coupling among measurement decisions, QPU execution
workloads, and communication demand when multiple QPUs share THz communication resources.

\item \textbf{We formulate a joint optimization problem for THz subband allocation, transmit power
allocation, and shot selection, for which we develop an adaptive scheduling policy based on PPO.} Building
upon the workflow model, the formulation accounts for shared spectrum and power constraints. These
decisions are coupled across resources and time: using more shots increases quantum execution demand
and the amount of returned data, while communication allocation determines when these results become
available for subsequent workflow steps. To coordinate these tradeoffs, we develop a structured
actor with separate branches for communication allocation and shot selection. The actor uses current
channel conditions, transmission backlogs, workflow stages, deadline information, and remaining
workflow targets to select actions toward a common objective for workflow execution.

\item \textbf{We develop a fully quantum-parameterized actor architecture for joint communication
allocation and shot selection.} Specifically, we replace the classical feature encoders and action
heads in both branches with modular parameterized quantum circuits, each using eight qubits. The
circuits encode observations and candidate descriptors through angle encoding with data
re-uploading, and process them using trainable single-qubit rotations and CNOT entangling layers.
Pauli-Z expectation values provide context across QPUs and determine subband selection scores,
parameters for power allocation in both directions, and scores for candidate shot counts. In the
measurement branch, the state encoding and candidate scoring circuits are coherently composed,
allowing each candidate to interact directly with the encoded workflow state. All trainable actor
parameters are quantum gate rotation angles, while fixed preprocessing and output transformations
preserve the original scheduling interfaces.

\item \textbf{We evaluate the proposed framework through numerical simulations and comparisons of
its individual components.} Under a common evaluation protocol, we compare fixed-shots scheduling,
adaptive communication allocation, adaptive shot allocation, and joint allocation to distinguish the
contributions of the two decision components. With the classical actor, adaptive communication
allocation and adaptive shot allocation improve the average reward by 11.32\% and 7.10\%,
respectively, relative to fixed-shots scheduling, while joint allocation achieves a 19.81\%
improvement. We further compare the quantum and classical actors using the same observation
features, candidate descriptors, and action constraints. The quantum actor reduces the parameter
count from 230,545 to 676, i.e., a reduction of 99.71\%, while retaining 88.65\% of the
classical full policy's average reward.

\end{itemize}

The remainder of this paper is organized as follows. Section II presents the system and
workflow model. Section III formulates the joint scheduling problem. Section IV describes the
workflow-aware scheduler with classical and quantum actors. Section V presents the numerical
results and resource analysis, and Section VI concludes the paper.

\input{section_ii}
\input{section_iii}

\input{section_iv}

\input{section_v}
\input{section_vi}

\bibliographystyle{IEEEtran}
\bibliography{references}

\end{document}

%% file: section_ii.tex

\section{System and Workflow Model}
\label{sec:system-model}

We consider a hybrid quantum--classical data center in which a classical
CPU/GPU/HPC host exchanges circuit information, execution instructions, and
measurement results with multiple QPUs over shared THz links. This section
defines the workflow, connects circuit characteristics and shot counts to
resource requirements, and models the communication service and useful
workflow progress.

\subsection{System Architecture and Workflow Evolution}
\label{subsec:model-architecture}

\begin{figure*}[t]
\centering
\includegraphics[width=0.75\textwidth]{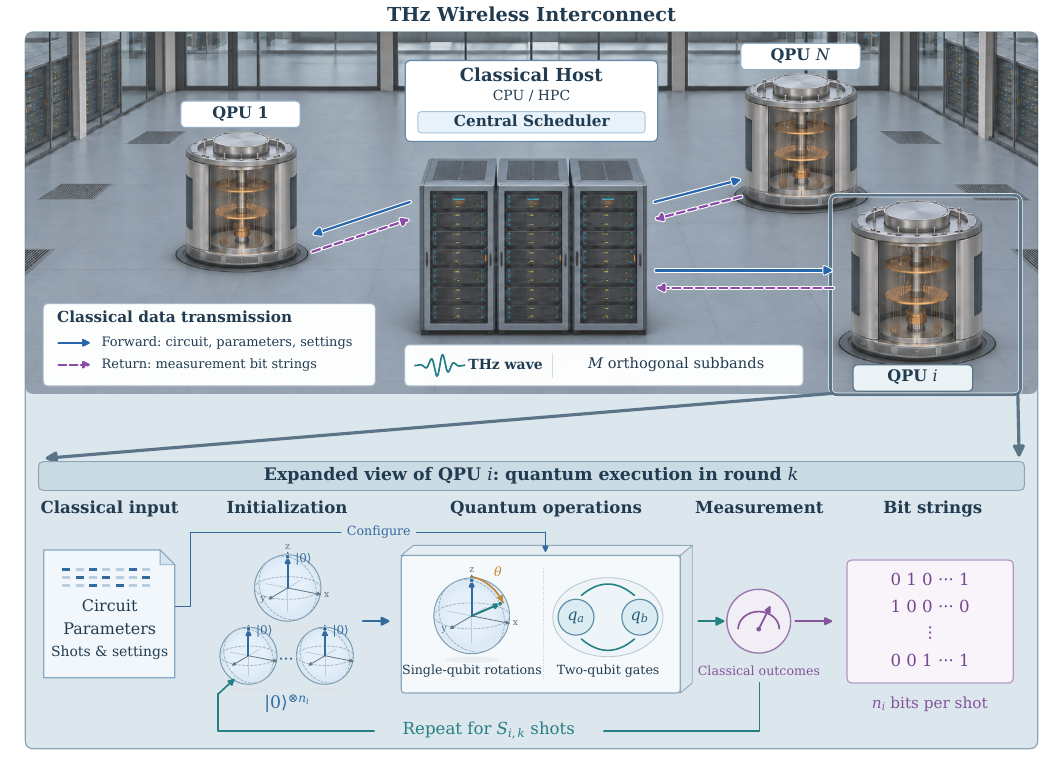}
\caption{Centralized classical host and spatially distributed QPUs connected
through THz wireless interconnect.The enlarged view illustrates state initialization, circuit execution, and measurement at QPU $i$, which are repeated for each shot to produce measurement bit strings.}
\label{fig:architecture}
\end{figure*}

We consider a centralized, multi-node quantum data-center architecture
consisting of a single highly capable classical CPU/GPU/HPC host and $N$
spatially distributed QPU nodes, as illustrated in Fig.~\ref{fig:architecture}.
The QPUs are indexed by $i\in\mathcal{N}=\{1,\ldots,N\}$.
The host performs classical processing and serves as the central scheduler
for communication resource allocation and shot selection. The THz links carry classical bit streams in both directions. The host
sends encoded circuit descriptions and parameter values to the QPUs for
execution. The QPUs return the measurement outcomes as bit strings.
The host processes these results and updates circuit parameters for
iterative workflows
\cite{mcclean2016theory,cranganore2024workflows,alexeev2024qcs}.
To model workflow evolution and resource allocation over time, we divide
the scheduling horizon into $T$ slots of duration $\Delta t$, indexed by
$t\in\{0,\ldots,T-1\}$. At the beginning of each slot, the scheduler
observes the current channel and workflow states and allocates communication
resources. For iterative workflows that require a shot decision, it also
selects the number of shots for the next round.

\begin{figure*}[t]
\centering
\includegraphics[width=0.8\textwidth]{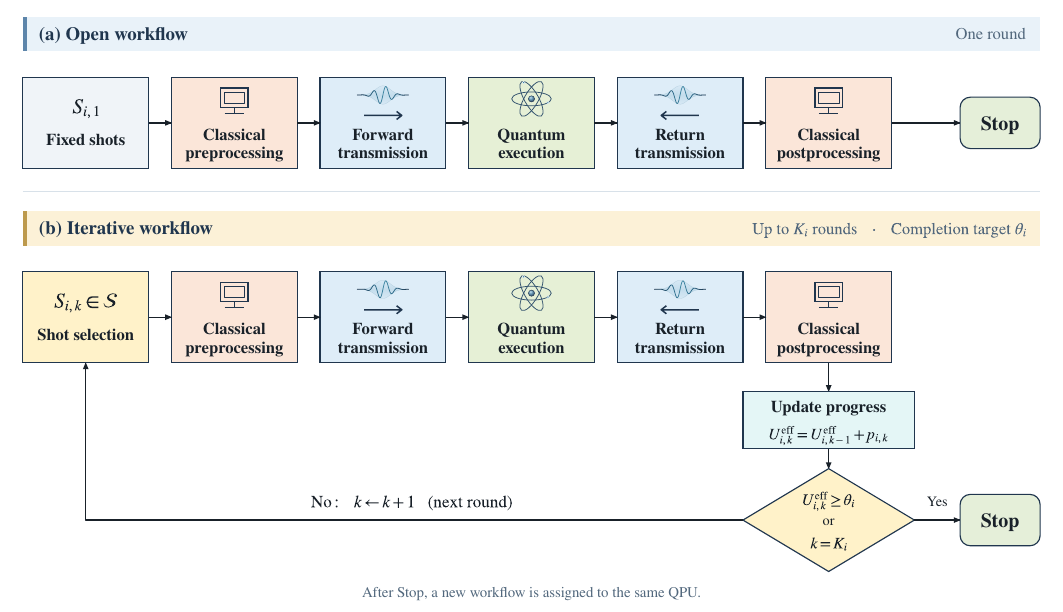}
\caption{Evolution of open and iterative workflows. An iterative workflow
ends when its progress target or round limit is reached.}
\label{fig:workflow}
\end{figure*}

A workflow describes the sequence of classical processing, quantum execution,
and communication between the classical host and a QPU. Each workflow has a fixed type, either open or iterative, as shown in
Fig.~\ref{fig:workflow}. An open workflow consists of one
round, whereas an iterative workflow contains up to $K_i$ rounds and reuses
the same circuit structure across rounds. In each round, the host performs
classical preprocessing and sends the circuit description or updated
parameters to the QPU. A shot consists of one execution of the quantum circuit followed by a
measurement. The QPU performs the specified number of shots and returns
the measurement results to the host for classical postprocessing. Each QPU holds one workflow at a time. Classical processing
and quantum execution for different workflows can proceed concurrently,
while their transmissions share the THz communication resources.

For an iterative workflow, the scheduler selects the number of shots before
each round. The workflow continues until its completion target is reached
or $K_i$ rounds have been executed. Open workflows use a number of shots
specified by the workload. When a workflow ends, a new workflow is assigned
to the same QPU, maintaining a continuous supply of tasks.

\subsection{Circuit Design and Workload Modeling}
\label{subsec:model-circuits}

The workflow assigned to QPU $i$ has circuit profile
\begin{equation}
\mathcal{C}_i=
(c_i,n_i,D_i,N_{1,i},N_{2,i},P_i,S_{\mathrm{ref},c_i}),
\label{eq:model-profile}
\end{equation}
where $c_i$ is the circuit family, $n_i$ is the number of measured qubits,
$D_i$ is the circuit depth, $N_{1,i}$ and $N_{2,i}$ are the single-qubit
and two-qubit gate counts, $P_i$ is the number of independent circuit
parameters, and $S_{\mathrm{ref},c_i}$ is the family-specific reference shot
count. We use four circuit families: variational quantum eigensolver (VQE),
quantum approximate optimization algorithm (QAOA), quantum machine learning
(QML), and sampling.

VQE estimates ground-state energies using a variational circuit. Its
template follows a hardware-efficient ansatz with general
single-qubit rotations and nearest-neighbor entangling gates
\cite{peruzzo2014vqe,kandala2017hardware}. Each rotation block applies a
three-parameter unitary to every qubit. Between successive blocks, two
alternating sets of disjoint controlled-NOT (CNOT) gates cover the edges of
a linear qubit chain. A template with $L$ repetitions therefore contains
$L+1$ rotation blocks and $L$ entangling blocks. This construction allows
the host to update the rotation angles while reusing the circuit structure.

QAOA addresses combinatorial optimization through alternating
problem-dependent cost and mixing operations \cite{farhi2014qaoa}.
We use MaxCut on a connected
3-regular graph with edge set $\mathcal{E}$, where
$|\mathcal{E}|=3n/2$. Each cost layer applies a
$\mathrm{CX}$--$R_Z$--$\mathrm{CX}$ sequence to every graph edge;
each mixing layer applies an $R_X$ rotation to every qubit. The circuit
starts with Hadamard gates and contains $L$ cost--mixer pairs. One cost
angle and one mixing angle are shared within each pair, giving $2L$
independent parameters.

QML tasks use trainable quantum circuits to learn from encoded input data.
We use a data re-uploading template with repeated input encoding and trainable
rotations \cite{perezsalinas2020reupload}. Each of its $L$ layers encodes
the input through $R_X$ gates, followed by trainable $R_Y$ and $R_Z$
rotations on each qubit and CNOT gates along a linear qubit chain. The input
remains fixed within a workflow, while the $2nL$ trainable rotation angles
can be updated across rounds.

Sampling tasks generate bit strings from the output probability distribution
of a quantum circuit. We use a template containing $L$ blocks of general
single-qubit rotations and CNOT gates along a linear qubit chain. Open
sampling workflows use fixed rotation angles. Iterative sampling workflows
use this template as a quantum circuit Born machine \cite{liu2018born},
with $3nL$ trainable rotation angles.

To model communication payloads and quantum execution time, we compile the
templates into the basis $\{R_Z,\mathrm{SX},\mathrm{CX}\}$ at optimization
level zero and extract
their gate counts, depths, and independent parameter counts
\cite{quetschlich2023mqtbench}. Here, $\mathrm{SX}$ is the
square-root-of-$X$ gate, and $\mathrm{CX}$ is CNOT. The selected decomposition
represents a general single-qubit rotation using three $R_Z$ gates and two
$\mathrm{SX}$ gates. The circuit depth $D_i$ is the number of sequential
gate layers after compilation, and $P_i$ counts the independent circuit
parameters, with each parameter counted once even when shared by multiple
gates. These resources are extracted before device-specific routing and
summarized in Table~\ref{tab}.

\begin{table*}[t]
\centering
\caption{Resource counts of the compiled workload templates.
$L$ is the number of repetitions and $n$ is the measured circuit width.
For sampling, $P=0$ for open tasks and $P=3nL$ for iterative tasks.}
\label{tab}
\footnotesize
\setlength{\tabcolsep}{8pt}
\renewcommand{\arraystretch}{1.15}
\begin{tabular}{@{}lcccc@{}}
\toprule
Family & Single-qubit gates $N_1$ & Two-qubit gates $N_2$
& Depth $D$ & Parameters $P$ \\
\midrule
VQE & $5n(L+1)$ & $(n-1)L$ & $7L+5$ & $3n(L+1)$ \\
QAOA & $3n+5nL+L|\mathcal{E}|$ & $2L|\mathcal{E}|$
& From compilation & $2L$ \\
QML & $11nL$ & $(n-1)L$ & $13L$ & $2nL$ \\
Sampling & $5nL$ & $(n-1)L$ & $7L$ & $\{0,3nL\}$ \\
\bottomrule
\end{tabular}
\end{table*}

Forward transmission carries the circuit description, circuit parameters,
and execution configuration. The full circuit description is uploaded in
the first round and retained at the QPU for iterative workflows. Later
rounds therefore require only updated parameters and configuration. The
encoded circuit description has size
$B^{\mathrm{tpl}}_i=\beta_1N_{1,i}+\beta_2N_{2,i}+h_{\mathrm{tpl}}$,
where $\beta_1$ and $\beta_2$ are the encoded bits per single-qubit and
two-qubit gate instruction, respectively, and $h_{\mathrm{tpl}}$ is the
circuit-description overhead.
For round $k$, the forward payload in bits is
\begin{equation}
B^{\mathrm{f}}_{i,k}=
\begin{cases}
B^{\mathrm{tpl}}_i+\beta_{\theta}P_i+h_{\mathrm{cfg}},
 & k=1,\\
\beta_{\theta}P_i+h_{\mathrm{cfg}},
 & k\geq2,
\end{cases}
\label{eq:model-forward-payload}
\end{equation}
where $\beta_{\theta}$ is the number of bits per parameter and
$h_{\mathrm{cfg}}$ is the per-round configuration overhead. Every open
workflow uses the first-round expression.

For return transmission, the QPU sends the measurement results to the host.
Let $S_{i,k}$ denote the number of shots in round $k$. The return payload
in bits is
\begin{equation}
B^{\mathrm{r}}_{i,k}=c_{\mathrm{u}}n_iS_{i,k},
\label{eq:model-return-payload}
\end{equation}
where $c_{\mathrm{u}}$ is an encoding factor for the returned measurement
data. The return payload increases linearly with the number of measured
qubits and the number of shots.

Repeated measurements also contribute to quantum execution costs
\cite{gonthier2022measurements}. We use an effective repetition time
\begin{equation}
\tau_i=\tau_0
\left(a_D+b_D\frac{D_i}{D_0}\right)
\left(\frac{n_i}{n_0}\right)^{\chi},
\label{eq:model-repetition-time}
\end{equation}
where $\tau_0$ is a reference time, $D_0$ and $n_0$ are reference depth
and width, $a_D,b_D\geq0$, and $\chi\geq0$ controls the width dependence.
The execution duration, in slots, is
\begin{equation}
L^{\mathrm{q}}_{i,k}=
L^{\mathrm{q}}_{\mathrm{setup}}+
\frac{S_{i,k}\tau_i}{\Delta t},
\label{eq:model-execution-slots}
\end{equation}
where $L^{\mathrm{q}}_{\mathrm{setup}}\geq1$ is the setup duration.
The total round duration also includes classical preprocessing and
postprocessing, with durations $L^{\mathrm{pre}}_{i,k}$ and
$L^{\mathrm{post}}_{i,k}$, respectively. These durations are measured in
slots and treated as constants within each round.
Equations~\eqref{eq:model-return-payload}
and~\eqref{eq:model-execution-slots} connect shot selection to both
return traffic and QPU occupation time.

\subsection{THz Channel and Resource Allocation}
\label{subsec:model-channel}

The total THz bandwidth $B$ is divided into $M$ orthogonal subbands
of equal bandwidth $W=B/M$. Subband $m\in\mathcal{M}=\{1,\ldots,M\}$
has center frequency $f_m$.

Let $x^d_{im}(t)\in\{0,1\}$ indicate that subband $m$ serves QPU $i$
in direction $d\in\{\mathrm{f},\mathrm{r}\}$, denoting forward and
return transmission. Each subband serves at most one transmission:
\begin{equation}
\sum_{i\in\mathcal{N}}
\bigl(x^{\mathrm{f}}_{im}(t)+x^{\mathrm{r}}_{im}(t)\bigr)\leq1,
\quad m\in\mathcal{M}.
\label{eq:model-subband-exclusivity}
\end{equation}
Subbands can be assigned only to QPUs in the corresponding transmission
stage. Separate subbands can support forward and return traffic in the same
slot.

For direction $d$, let $P^d$ be the total power budget and
$n_i^d(t)=\sum_{m\in\mathcal{M}}x^d_{im}(t)$ the number of subbands
assigned to QPU $i$. Let $v_i^d(t)$ denote the fraction of $P^d$ allocated
to QPU $i$, with $v_i^d(t)=0$ when $n_i^d(t)=0$. When at least one subband
is assigned in direction $d$, the power fractions satisfy
\begin{equation}
v_i^d(t)\geq0,\qquad
\sum_{i\in\mathcal{N}}v_i^d(t)=1.
\label{eq:model-power-shares}
\end{equation}
Power is split equally across the subbands assigned to the same QPU and
direction:
\begin{equation}
p^d_{im}(t)=
\begin{cases}
P^dv_i^d(t)/n_i^d(t),&x^d_{im}(t)=1,\\
0,&x^d_{im}(t)=0.
\end{cases}
\label{eq:model-band-power}
\end{equation}

The THz channel model accounts for free-space spreading, molecular
absorption, blockage, and slow fading
\cite{han2022channels,jornet2011channel,han2023molecular}.
Let $d_i$ be the distance between the host and QPU $i$. The channel power
gain on subband $m$ is
\begin{equation}
\begin{split}
g_{im}(t)={}&\left(\frac{c}{4\pi f_m d_i}\right)^2
\exp\!\left[-\kappa_{\mathrm{abs}}(f_m)d_i\right]\\
&\times\chi_i(t)10^{z_i(t)/10},
\end{split}
\label{eq:model-channel-gain}
\end{equation}
where $c$ is the speed of light, $\kappa_{\mathrm{abs}}(f_m)$ is the
molecular absorption coefficient in $\mathrm{m}^{-1}$, $\chi_i(t)$ is the
blockage attenuation factor, and $z_i(t)$ is slow fading in dB.

We write $\chi_i(t)=10^{-L_{\mathrm{blk}}b_i(t)/10}$, where $b_i(t)=1$
denotes blockage and $L_{\mathrm{blk}}$ is the blockage loss in dB.
The blockage state follows a two-state Markov chain, with probabilities
$p_{01}$ and $p_{10}$ of entering and leaving the blocked state,
respectively.

Slow fading evolves as
\begin{equation}
\begin{aligned}
z_i(t)&=\rho_{\mathrm{f}}z_i(t-1)+\epsilon_i(t),\\
\epsilon_i(t)&\sim
\mathcal{N}\!\left(0,\sigma_{\mathrm{f}}^2(1-\rho_{\mathrm{f}}^2)\right),
\end{aligned}
\label{eq:model-fading}
\end{equation}
where $\rho_{\mathrm{f}}$ is the temporal correlation coefficient and
$\sigma_{\mathrm{f}}$ is the stationary standard deviation. Blockage and
fading are shared across the subbands of each QPU and evolve independently
across QPUs.

Let $G_{\mathrm{tx}}$ and $G_{\mathrm{rx}}$ be the transmit and receive
antenna gains, and let $N_0$ be the noise power spectral density. The
unit-power SNR coefficient is
$\bar\gamma_{im}(t)=G_{\mathrm{tx}}G_{\mathrm{rx}}g_{im}(t)/(N_0W)$.
The two directions use the same nominal channel and separate power budgets.
For direction $d$, the received SNR is
$\gamma^d_{im}(t)=p^d_{im}(t)\bar\gamma_{im}(t)$, and the transmission
rate in bits/s is
\begin{equation}
R^d_{im}(t)=W\log_2\!\left(
1+\gamma^d_{im}(t)\right).
\label{eq:model-rate}
\end{equation}
Orthogonal subbands provide interference-free service in this model.
The service available to QPU $i$ in a slot is
\begin{equation}
\mu_i^d(t)=\Delta t\sum_{m\in\mathcal{M}}
x^d_{im}(t)R^d_{im}(t).
\label{eq:model-service}
\end{equation}
Let $\widetilde{\mu}_i^d(t)$ denote the number of bits actually transmitted
in the slot. Transmission proceeds at the assigned rates until the remaining
payload has been delivered.
During an active transmission, the remaining payload $Q_i^d(t)$ follows
\begin{equation}
Q_i^d(t+1)=Q_i^d(t)-\widetilde{\mu}_i^d(t).
\label{eq:model-backlog}
\end{equation}
The payload is initialized from
$B^{\mathrm{f}}_{i,k}$ or $B^{\mathrm{r}}_{i,k}$ for the corresponding
transfer, and the stage completes when its backlog reaches zero.

\subsection{Workflow Progress Model}
\label{subsec:model-progress}

We model the progress of an iterative workflow based on the measurement
quality achieved in each round. In round $k$, the scheduler selects the
number of shots $S_{i,k}\in\mathcal{S}$ for QPU $i$, where
$\mathcal{S}=\{S^{(1)},\ldots,S^{(K_s)}\}$ contains $K_s$ candidate shot
counts. With a finite number of shots, measurement estimates are subject
to statistical error. For $S$ independent outcomes normalized
to $[0,1]$, Hoeffding's inequality \cite{hoeffding1963probability} gives
\begin{equation}
\Pr\{|\overline{Y}_S-\mathbb{E}[Y]|\geq\varepsilon\}
\leq2\exp(-2S\varepsilon^2),
\label{eq:model-hoeffding}
\end{equation}
where $\overline{Y}_S$ is the sample mean and $\varepsilon$ is an
estimation tolerance. For a reference failure probability
$\delta_{\mathrm{ref}}\in(0,1)$, choose
$\varepsilon_{\mathrm{ref},i}^2=
\ln(2/\delta_{\mathrm{ref}})/(2S_{\mathrm{ref},c_i})$ and define
$c_\delta=\ln(2/\delta_{\mathrm{ref}})$. We then use the relative
quality factor
\begin{equation}
q_i(S)=
\frac{1-2\exp\!\left(
-c_\delta\frac{S}{S_{\mathrm{ref},c_i}}\right)}
{1-\delta_{\mathrm{ref}}}.
\label{eq:model-shot-quality}
\end{equation}
This normalization gives $q_i(S_{\mathrm{ref},c_i})=1$.

Gate and readout errors also affect circuit reliability
\cite{preskill2018nisq}. Assuming independent operation errors, we use
the circuit fidelity factor
\begin{equation}
F_i=(1-e_1)^{N_{1,i}}(1-e_2)^{N_{2,i}}(1-e_{\mathrm{m}})^{n_i},
\label{eq:model-fidelity}
\end{equation}
where $e_1$, $e_2$, and $e_{\mathrm{m}}$ are the single-qubit gate,
two-qubit gate, and readout error probabilities.

To reflect the convergence behavior of iterative algorithms, we model
the nominal progress in each round using geometric decay. For round $k$,
the nominal progress opportunity is
\begin{equation}
A_{c_i,k}=a_0\rho_{\mathrm{u}}^{k-1}
\ln(1+S_{\mathrm{ref},c_i}),
\label{eq:model-progress-opportunity}
\end{equation}
where $a_0>0$ sets the utility scale and $\rho_{\mathrm{u}}\in(0,1]$
describes diminishing progress opportunities across rounds. The resulting
progress increment in round $k$ is given by
\begin{equation}
\Delta u_{i,k}=F_iA_{c_i,k}q_i(S_{i,k}).
\label{eq:model-nominal-progress}
\end{equation}
These expressions define confidence-weighted utility for system scheduling.

Iterative quantum--classical algorithms rely on measurement results to
update circuit parameters, so delays in result delivery can postpone
subsequent rounds \cite{seelam2026reference}. To account for latency at
both the communication and workflow levels, we introduce two soft deadlines
for each round. The return deadline $D^{\mathrm{r}}_{i,k}$ specifies the
allowed time from quantum execution completion to result delivery, while
the full-round deadline $D^{\mathrm{w}}_{i,k}$ specifies the allowed time
from preprocessing to postprocessing. Both deadlines are derived from
reference resource requirements
\begin{equation}
\begin{aligned}
\widehat{R}&=\frac{MW}{2}
\log_2\!\left(1+10^{\overline{\gamma}/10}\right),\\
\overline{\gamma}&=\frac{1}{M}\sum_{m\in\mathcal{M}}
\gamma_m^{\mathrm{ref}},\\
\widehat{L}(b)&=\frac{b}{\widehat{R}\Delta t}.
\end{aligned}
\label{eq:model-deadline-reference}
\end{equation}
Here $\gamma_m^{\mathrm{ref}}$ is a fixed reference SNR in dB for subband
$m$, $\widehat{R}$ is a reference rate with a one-half efficiency factor,
and $\widehat{L}(b)$ converts $b$ bits into a reference transmission
duration in slots. These reference quantities remain fixed as realized
channels and power allocations change.

For iterative workflows, let $B^{\mathrm{r}}_{i,\mathrm{ref}}$ and
$L^{\mathrm{q}}_{i,\mathrm{ref}}$ denote the return payload and quantum
execution duration at $S_{\mathrm{ref},c_i}$. Open workflows use their
specified shots. The deadlines, measured in slots, are
\begin{equation}
D^{\mathrm{r}}_{i,k}=
m_{\mathrm{r}}+
s_{\mathrm{r}}\widehat{L}(B^{\mathrm{r}}_{i,\mathrm{ref}}),
\label{eq:model-return-deadline}
\end{equation}
and
\begin{equation}
\begin{split}
D^{\mathrm{w}}_{i,k}
=m_{\mathrm{w}}+s_{\mathrm{w}}\bigl[
&L^{\mathrm{pre}}_{i,k}
+\widehat{L}(B^{\mathrm{f}}_{i,k})
+L^{\mathrm{q}}_{i,\mathrm{ref}}\\
&+\widehat{L}(B^{\mathrm{r}}_{i,\mathrm{ref}})
+L^{\mathrm{post}}_{i,k}\bigr],
\end{split}
\label{eq:model-round-deadline}
\end{equation}
where $m_{\mathrm{r}}$ and $m_{\mathrm{w}}$ are additive margins in slots,
and $s_{\mathrm{r}}$ and $s_{\mathrm{w}}$ scale the reference durations.
We choose these margin and scaling parameters separately for open and
iterative workflows to reflect their different latency requirements.

Let $T^{\mathrm{r}}_{i,k}$ be the time from quantum execution completion
to return transmission completion, including waiting for communication
service. Let $T^{\mathrm{w}}_{i,k}$ measure the full round from the start
of preprocessing to the end of postprocessing. Both durations are measured
in seconds. Shot selection for an iterative workflow occupies one slot
before preprocessing and is excluded from $T^{\mathrm{w}}_{i,k}$.
Lateness is zero when the corresponding deadline is met. For a delayed
return or round, lateness in seconds is
\begin{equation}
\ell^a_{i,k}=T^a_{i,k}-D^a_{i,k}\Delta t,
\quad a\in\{\mathrm{r},\mathrm{w}\}.
\label{eq:model-lateness}
\end{equation}
Following utility-based scheduling in quantum clouds
\cite{ravi2021adaptive}, we model lateness as reducing the effective
progress contributed by each round.

The completion target for an iterative workflow is
\begin{equation}
\theta_i=\eta_{\mathrm{stop}}F_{\mathrm{nom}}
\sum_{k=1}^{K_i}A_{c_i,k},
\label{eq:model-target}
\end{equation}
where $K_i$ is the maximum number of rounds,
$\eta_{\mathrm{stop}}\in(0,1]$ specifies the required fraction of nominal
progress, and $F_{\mathrm{nom}}$ is a common nominal fidelity.
The target is determined before shot selection and remains fixed
throughout the workflow. Circuits with lower $F_i$ face a more demanding
target relative to their attainable increments.

After postprocessing, the round contributes effective progress $p_{i,k}$,
and the accumulated progress is updated as
\begin{equation}
\begin{aligned}
p_{i,k}
&=\Delta u_{i,k}
\exp\!\bigl(-\omega_{\mathrm{r}}\ell^{\mathrm{r}}_{i,k}
-\omega_{\mathrm{w}}\ell^{\mathrm{w}}_{i,k}\bigr),\\
U^{\mathrm{eff}}_{i,k}&=U^{\mathrm{eff}}_{i,k-1}+p_{i,k},
\qquad U^{\mathrm{eff}}_{i,0}=0,
\end{aligned}
\label{eq:model-effective-progress}
\end{equation}
where $\omega_{\mathrm{r}}$ and $\omega_{\mathrm{w}}$ are nonnegative
lateness sensitivities in s$^{-1}$. The workflow completes as soon as
$U^{\mathrm{eff}}_{i,k}\geq\theta_i$; otherwise, it continues until the
maximum $K_i$ rounds have been executed. Open workflows end after their
single round. This model links measurement quality, QPU occupation,
communication delay, and useful completion, providing the basis for the
joint scheduling objective in Section~III.

%% file: section_iii.tex
\section{Problem Formulation}
\label{sec:joint-scheduling}

The models in Section~II connect shot selection to measurement quality,
quantum execution time, and return traffic. We now formulate the joint
scheduling problem and describe it as a Markov decision process (MDP).
The objective is to support workflow progress and timely completion over
the scheduling horizon.

Let $a(t)=(\boldsymbol x(t),\boldsymbol v(t),
\boldsymbol S^{\mathrm{next}}(t))$ denote the joint action, comprising
subband assignments, directional power fractions, and next-round shots.
Let $\mathcal A(s)$ contain actions satisfying the stage, subband, power,
and shot constraints in Section~II. Every subband is assigned whenever an
eligible QPU exists. Shots are selected before each iterative round
and remain fixed within that round; open workflows
retain their specified shots.

Rewards are issued when postprocessing finishes. Using the effective
progress and lateness defined in Section~II-D, the iterative-round and
open-workflow rewards are
\begin{equation}
\begin{aligned}
r^{\mathrm{it}}_{i,k}={}&w_{\mathrm p}\frac{p_{i,k}}{\theta_i}
-w_\ell\sum_{a\in\{\mathrm r,\mathrm w\}}
\frac{\ell^a_{i,k}}{D^a_{i,k}\Delta t}
-w_{\mathrm k}+b_{i,k},\\
r^{\mathrm{op}}_i={}&w_{\mathrm o}\mathbf1\!\left\{
T^{\mathrm w}_{i,1}\leq D^{\mathrm w}_{i,1}\Delta t\right\}
-\sum_{a\in\{\mathrm r,\mathrm w\}}\lambda_a\ell^a_{i,1}.
\end{aligned}
\label{eq:joint-event-rewards}
\end{equation}
The positive weights $w_{\mathrm p},w_\ell,w_{\mathrm k}$ balance normalized
progress, lateness, and round cost. The terminal term $b_{i,k}$ equals
$w_{\mathrm c}>0$ upon reaching the target, $-w_{\mathrm c}$ when the round
limit is reached below the target, and zero otherwise. Reaching the target
in the final allowed round counts as success. For open workflows,
$w_{\mathrm o}>0$ rewards completion within the full-round deadline, while
the nonnegative coefficients $\lambda_a$, in $\mathrm{s}^{-1}$, penalize
lateness. Reward weights are fixed across policies and specified in the
numerical settings.

Let $\mathcal E_{\mathrm{it}}(t)$ and $\mathcal E_{\mathrm{op}}(t)$ contain
the iterative rounds and open workflows whose postprocessing finishes in
slot $t$. The slot reward and joint objective are
\begin{equation}
\begin{aligned}
r(t)&=\sum_{(i,k)\in\mathcal E_{\mathrm{it}}(t)}r^{\mathrm{it}}_{i,k}
+\sum_{i\in\mathcal E_{\mathrm{op}}(t)}r^{\mathrm{op}}_i,\\
\underset{\pi}{\operatorname{maximize}}\quad&
J(\pi)=\mathbb E_\pi\!\left[\sum_{t=0}^{T-1}r(t)\right]\\
\operatorname{subject\ to}\quad&
a(t)\in\mathcal A(s(t)),\quad t=0,\ldots,T-1.
\end{aligned}
\label{eq:joint-problem}
\end{equation}
The expectation covers channel evolution, sampled workflows, and randomized
actions. A causal policy uses only information already available. Empty
event sets contribute zero, and unfinished workflows receive no additional
horizon-end reward or penalty.

A slot-level rate objective alone does not capture this coupling: a shot
decision changes work in later slots, when both the channel and competing
workflows may differ. The MDP retains these temporal dependencies.
Its state $s(t)$ records channel
gains, blockage, fading, and each workflow's type, circuit profile, stage,
round index and limit, shots, remaining payloads, and processing counters.
It also contains deadlines, timing information, target, and accumulated
progress. The service and stage rules in Section~II, together with channel
evolution and replacement workflows, define
$\mathsf P(s(t+1)\mid s(t),a(t))$. Workflow completion releases a new
workflow while the scheduling episode continues until $T$.
The actor receives an observation $o(t)$, formed by extracting and
normalizing features from the system state $s(t)$, and selects an action
$a(t)\sim\pi(\cdot\mid o(t))$. Section~IV describes the input features
and scheduling policy.

%% file: section_iv.tex
\section{Workflow-Aware Scheduling with Classical and Quantum Actors}
\label{sec:ppo-policy}

\begin{figure*}[t]
\centering
\includegraphics[width=0.8\textwidth]{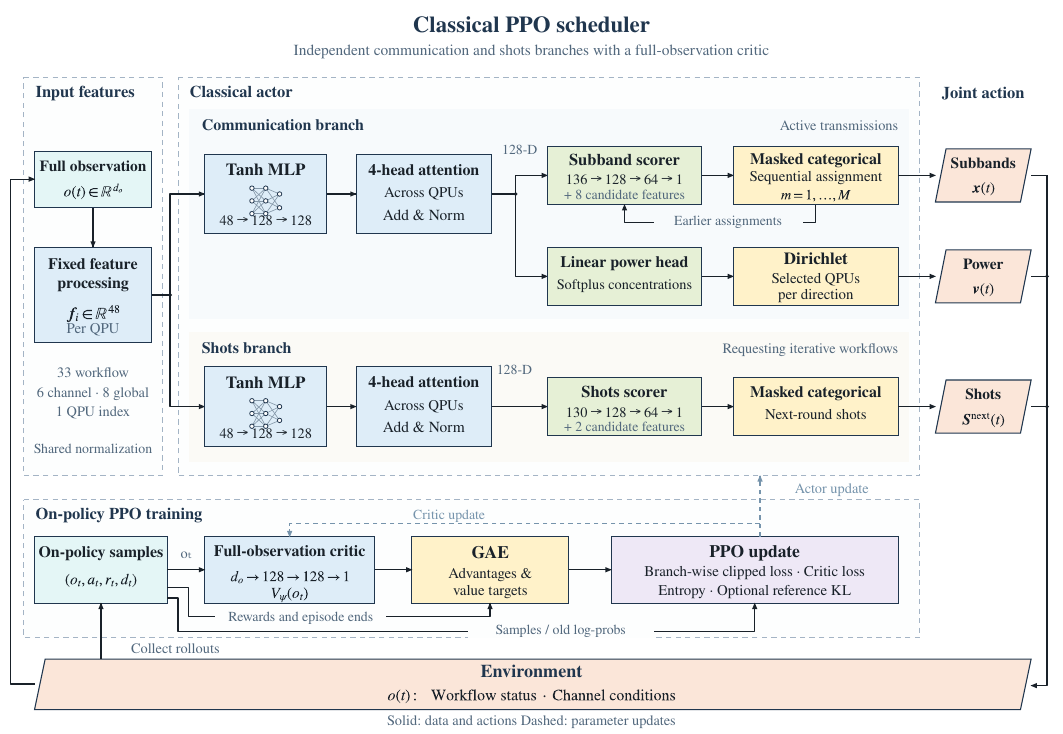}
\caption{Structured classical actor--critic architecture and branch-wise PPO
updates for joint communication scheduling and shot selection.}
\label{fig:classical-ppo}
\end{figure*}

The policy separates communication and shots decisions because they become
eligible at different times. The communication branch allocates resources
to active transmissions in each slot, while the shots branch acts before
each iterative round. The communication and shots
branches share the same reward, which accounts for workflow progress,
lateness, and completion.
We first develop a classical PPO scheduler to learn a joint scheduling policy
\cite{schulman2017ppo}. To reduce the actor parameter count, we then distill
the learned policy into a QNN actor with the same input features and action
interfaces.

\subsection{Structured PPO Scheduler}
\label{subsec:ppo-architecture}

Figure~\ref{fig:classical-ppo} shows the classical actor--critic architecture.
The actor makes scheduling decisions using the channel conditions and
workflow status in the observation $o(t)$. For each QPU $i$, we organize
this information into an input vector
$\boldsymbol f_i=[\boldsymbol q_i,\boldsymbol l_i,\boldsymbol g,\eta_i]
\in\mathbb R^{48}$, where $\boldsymbol q_i\in\mathbb R^{33}$ contains
workflow features, $\boldsymbol l_i\in\mathbb R^6$ contains local channel
summaries, $\boldsymbol g\in\mathbb R^8$ contains system-wide summaries,
and $\eta_i$ is a normalized QPU index. The workflow features
describe stage, type, round and progress, remaining work, measurement,
timing, and circuit references. Local summaries contain the means and largest values of normalized SNR
and encoded nominal rate, plus blockage and fading. Global
summaries contain forward, return, and decision fractions, two mean backlogs, mean
progress-to-target ratio, mean return time, and smallest round slack.
Link features use a fixed reference power before allocation, and all
normalizations are shared by the classical and quantum actors.
The full observation has $d_o=2NM+35N+2$ entries, or 174 for $N=M=4$.

Let $\vartheta$ and $\psi$ denote actor and critic parameters.
The two branches independently encode $\boldsymbol f_i$ with tanh layers
of widths 48, 128, and 128, followed by four-head self-attention, a residual
connection, and layer normalization \cite{vaswani2017attention}.
The communication scorer combines a 128-dimensional embedding with eight
candidate features and uses widths 136, 128, 64, and 1. These candidate
features describe the link, subband index, direction, and earlier
assignments. The shots scorer uses widths 130, 128, 64, and 1, including
the descriptor
$\boldsymbol e_j=[S^{(j)}/S_{\mathrm{hi}},
\ln(S^{(j)}/S_{\mathrm{hi}})]$, where $S_{\mathrm{hi}}$ is the largest
allowed shot count. Scorer weights are shared across QPUs and candidates.
The critic uses widths $d_o$, 128, 128, and 1.

Subband assignments are generated sequentially:
\begin{equation}
\pi_\vartheta^{\mathrm{assign}}(a_1,\ldots,a_M\mid o)
=\prod_{m=1}^{M}\pi_\vartheta(a_m\mid o,a_{<m}),
\label{eq:ppo-autoregressive}
\end{equation}
where $a_{<m}$ contains earlier assignments. Conditioning on these choices
lets later subbands account for resources already assigned in the slot.
The mask permits only QPUs in forward or return transmission, or idle when
none is eligible. Each subband receives one categorical decision, enforcing
its exclusive assignment. Power shares
over selected QPUs follow a Dirichlet distribution with concentrations
$\alpha_i^d=\ln(1+\exp u_i^d)$, where $u_i^d$ is a linear-head output
from the communication embedding.
The shares sum to one within each active direction and are converted to
power using its budget in Section~II-C. Directions with zero or one selected
QPU use deterministic zero or unit shares. Shot scores define a categorical distribution only for requesting
iterative workflows. During evaluation, the actor uses the highest valid
categorical score and the Dirichlet mean. The communication likelihood
includes assignment probabilities and active power densities; the shots
likelihood includes only requesting QPUs.

\begin{figure*}[t]
\centering
\includegraphics[width=0.75\textwidth]{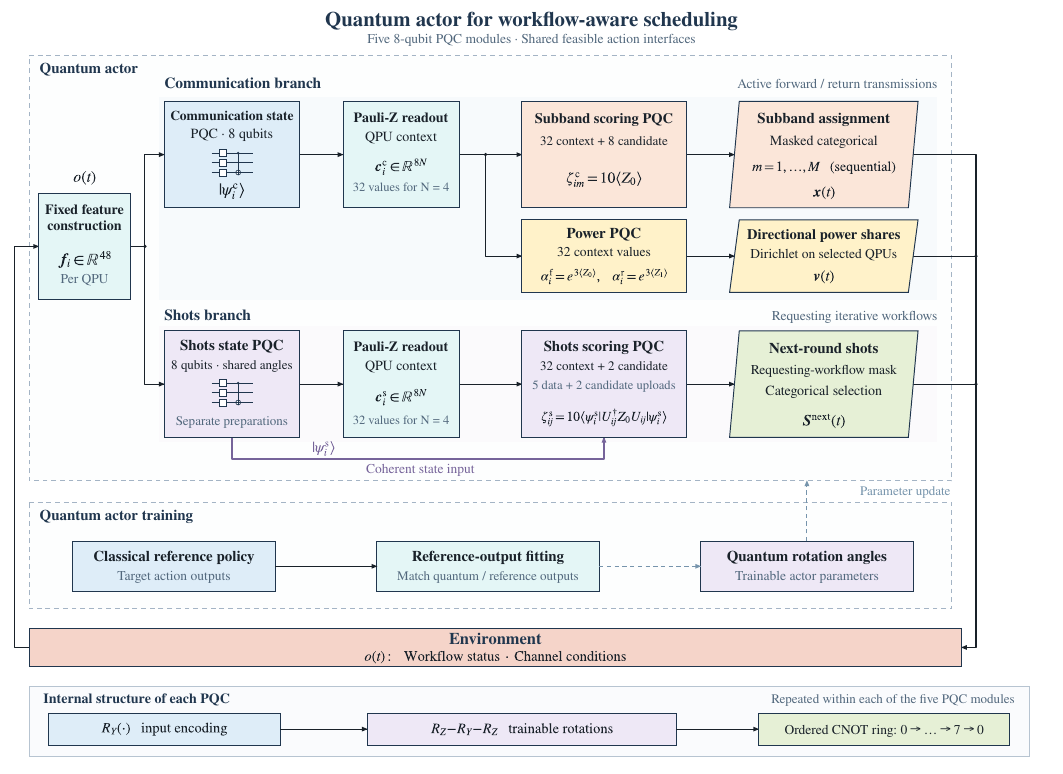}
\caption{Quantum actor with five eight-qubit PQC modules, coherent shot
scoring, and reference-output fitting.}
\label{fig:quantum-actor}
\end{figure*}

A critic estimates future return from the full observation.
For PPO updates, let $\widetilde r_t=c_r r(t)$ be the scaled reward,
$\gamma_{\mathrm{RL}}$ the discount factor, and $d_t$ the episode-end
indicator. Generalized advantage estimation \cite{schulman2015gae} gives
\begin{equation}
\begin{aligned}
\delta_t&=\widetilde r_t+\gamma_{\mathrm{RL}}(1-d_t)
V_\psi(o_{t+1})-V_\psi(o_t),\\
\widehat A_t&=\delta_t+\gamma_{\mathrm{RL}}\lambda_{\mathrm{GAE}}
(1-d_t)\widehat A_{t+1}.
\end{aligned}
\label{eq:ppo-gae}
\end{equation}
Here $c_r>0$ is fixed and $\lambda_{\mathrm{GAE}}$ controls the estimator.
The value target is $\widehat R_t=\widehat A_t+V_\psi(o_t)$; advantages
are then standardized. Individual workflow completion does not set $d_t$.
Discounting is used for policy updates, while evaluation uses
$J(\pi)$ in Section~III.

For branch $b\in\{\mathrm c,\mathrm s\}$, the probability ratio is
$\rho_t^b=\pi_\vartheta^b(a_t^b\mid o_t)/
\pi_{\vartheta_{\mathrm{old}}}^b(a_t^b\mid o_t)$, where the old policy
generated the samples. Define the clipped surrogate contribution
\begin{equation}
g_\epsilon(\rho,A)=
\begin{cases}
(1+\epsilon)A,&A\geq0,\ \rho>1+\epsilon,\\
(1-\epsilon)A,&A<0,\ \rho<1-\epsilon,\\
\rho A,&\text{otherwise}.
\end{cases}
\label{eq:ppo-clipped-integrand}
\end{equation}
For $\epsilon\in(0,1)$, $L_{\mathrm{clip}}^b$ averages
$g_\epsilon(\rho_t^b,\widehat A_t)$ over slots in which branch $b$
makes a decision. The update loss is
\begin{equation}
\begin{split}
L={}&-\sum_b L_{\mathrm{clip}}^b
+\frac{c_V}{2}\mathbb E[(V_\psi(o_t)-\widehat R_t)^2]\\
&-c_H\mathbb E[\mathsf H(\pi_\vartheta)]+\beta\mathcal K.
\end{split}
\label{eq:ppo-loss}
\end{equation}
The coefficients $c_V,c_H$ weight critic fitting and entropy.
When updates are regularized around a reference policy, $\mathcal K$
sums reference-to-current categorical and Dirichlet KL terms, weighted
by $\beta$; subband terms use scores before any assignment in the slot.

\subsection{QNN-Based Actor Design}
\label{sec:quantum-actor}
\label{subsec:quantum-architecture}

Figure~\ref{fig:quantum-actor} shows the quantum actor. We replace the
trainable actor encoders, attention layers, and decision
heads with parameterized quantum circuits (PQCs) \cite{benedetti2019pqc}.
The feature processing, stage masks, and feasible action interfaces follow
Section~IV-A, so both actors address the same scheduling problem.
The quantum actor is obtained by distilling the trained classical PPO policy
described in Section~IV-A \cite{hinton2015distilling}; its trainable
parameters are exclusively quantum rotation angles.

Each main module uses eight qubits and data re-uploading
\cite{perezsalinas2020reupload}. Input coordinates are encoded eight at a
time using $R_Y((\pi/5)z)$ rotations; the last group encodes only available
coordinates. Each upload is followed by $R_Z$, $R_Y$, and $R_Z$ rotations
on every qubit and an ordered CNOT ring through wires zero to seven and
back to zero. Repeated uploads interleave the input coordinates with
trainable rotations and entangling gates.
Separate communication and shots state circuits encode the same
48-dimensional input:
\begin{equation}
\begin{aligned}
|\psi_i^b\rangle&=U_{\vartheta_b}(\boldsymbol f_i)|0\rangle^{\otimes8},\\
h_{ij}^b&=\langle\psi_i^b|Z_j|\psi_i^b\rangle,
\quad j=0,\ldots,7.
\end{aligned}
\label{eq:quantum-state-context}
\end{equation}
Here $Z_j$ is the Pauli-$Z$ operator on wire $j$. The context
$\boldsymbol c_i^b$ concatenates the focused QPU's eight expectations
first, followed by all other QPUs in index order. Its dimension is $8N$,
equal to 32 for the selected four-QPU architecture. This context gives each
focused decision information about competing workflows. Each module shares
its parameters across QPUs and candidates.

The communication scorer receives this context and eight candidate
features, giving 40 inputs for $N=4$. A separate power circuit receives
the 32 context values. Both start from $|0\rangle^{\otimes8}$.
The shots scorer receives 34 inputs: the shots context and
$\boldsymbol e_j$. It acts on the focused encoded workflow state
$|\psi_i^{\mathrm s}\rangle$. Its transformation $U_{ij}$ consists of
five ordinary uploads followed by two additional candidate uploads.
Each extra upload applies $R_Y(\pi e_{j0})$ and $R_Y(\pi e_{j1})$ on
wires zero and one, followed by a full variational layer and CNOT ring.
The action outputs are
\begin{equation}
\begin{aligned}
\zeta^{\mathrm c}_{im}&=10\langle Z_0\rangle_{im}^{\mathrm{score}},\\
\alpha_i^{\mathrm f}&=e^{3\langle Z_0\rangle_i^{\mathrm{power}}},\qquad
\alpha_i^{\mathrm r}=e^{3\langle Z_1\rangle_i^{\mathrm{power}}},\\
\zeta^{\mathrm s}_{ij}&=10\langle\psi_i^{\mathrm s}|
U_{ij}^{\dagger}Z_0U_{ij}|\psi_i^{\mathrm s}\rangle.
\end{aligned}
\label{eq:quantum-action-outputs}
\end{equation}
The communication and shots scores use the same categorical interfaces
as the classical actor; the positive $\alpha_i^d$ define its Dirichlet
power distribution. The coherent shots path lets each candidate interact
with the encoded state before readout. Context measurement uses separate
circuit preparations, and the focused state is prepared again for each
candidate evaluation on a device.

The policy evaluation uses ideal statevector expectations. On a device,
these expectations require repeated circuit preparations and measurements.

%% file: section_v.tex

\section{Numerical Results}
\label{sec:numerical}

In this section, we evaluate the scheduling performance of the proposed
PPO-based classical scheduler. We first quantify the contributions of
communication allocation and shot selection and examine how shot choices
vary across task types. We then compare the classical and quantum actors to
assess the parameter reduction and the scheduling reward retained by the
quantum actor. We also examine sensitivity to the progress-decay factor
and channel blockage.

\subsection{Simulation Settings and Compared Policies}
\label{subsec:numerical-settings}

The system contains four QPUs sharing four THz subbands with a total bandwidth
of 5~GHz. Each simulation run contains 1,000 slots of 1~ms. A workflow is open with
probability 0.45 and iterative with probability 0.55, and a new workflow is
assigned after its predecessor terminates. The probabilities of VQE, QAOA,
QML, and Sampling are 0.35, 0.30, 0.20, and 0.15, respectively. Circuit
resources are extracted from the compiled templates in Section~II-B, giving
a catalog of 358 profiles. Table~\ref{tab:numerical-settings} lists the
principal settings.

For the simulations, the effective subband link budgets are calibrated to
the reference SNRs in Table~\ref{tab:numerical-settings} at a distance of
1~m and unit normalized transmit power, before absorption, blockage, and
fading losses are applied. Transmit powers are normalized by a common
reference power, and the tabulated attenuation coefficients are converted
from dB/m to the absorption coefficients used in
\eqref{eq:model-channel-gain}.

The reference shots for VQE, QAOA, QML, and Sampling are
$\{1000,750,500,500\}\times10^3$, respectively. Before each iterative round,
the scheduler selects from
$\{500,600,700,750,800,875,1000\}\times10^3$ shots. For an open workflow,
the shot count is fixed when the task is generated.

\begin{table}[t]
\centering
\caption{Principal simulation settings. Power is in normalized units;
attenuation is an effective subband calibration in dB/m. Deadline margins
are in slots. Listed round limits, processing durations, and open-workflow
shot counts are sampled uniformly.}
\label{tab:numerical-settings}
\footnotesize
\renewcommand{\arraystretch}{1.08}
\begin{tabular}{@{}>{\raggedright\arraybackslash}p{0.43\columnwidth}
>{\raggedright\arraybackslash}p{0.52\columnwidth}@{}}
\toprule
Parameter & Value \\
\midrule
QPUs / subbands / bandwidth & $4$ / $4$ / $5$~GHz \\
Slot duration / simulation length & $1$~ms / $1000$ slots \\
QPU distances & $1,1.5,2,2.5$~m \\
Subband reference SNRs & $18,17.5,17,16.5$~dB \\
Effective subband attenuation & $0.10,0.12,0.14,0.16$~dB/m \\
Distance-loss exponent & $2$ \\
Forward / return power budgets & $2$ / $8$ \\
Blockage loss; $p_{01},p_{10}$ & $25$~dB; $0.02,0.15$ \\
Fading correlation / deviation & $0.95$ / $2$~dB \\
Iterative probability / round limit & $0.55$ / $\{15,20,25\}$ \\
Open-workflow shots & $\{200,500,750,1000\}\times10^3$ \\
Preprocessing, open / iterative & $\{1,2,3\}$ / $\{1,2\}$ slots \\
Postprocessing, both types & $\{1,2\}$ slots \\
Gate-instruction bits $(\beta_1,\beta_2)$ & $(1024,2048)$ bits/gate \\
Parameter encoding $\beta_\theta$ & $32$ bits/parameter \\
Template / configuration overhead & $h_{\mathrm{tpl}}=4096$, $h_{\mathrm{cfg}}=4096$ bits \\
Reference time / depth / width & $4$~ns / $64$ / $16$ \\
Execution coefficients & $a_D=0.35$, $b_D=0.65$, $\chi=0.20$ \\
Setup / return encoding factor & $1$ slot / $c_{\mathrm u}=3$ \\
Gate and readout errors & $e_1=10^{-4}$, $e_2=10^{-3}$, $e_{\mathrm m}=0.005$ \\
Progress parameters & $a_0=1$, $\rho_{\mathrm u}=0.85$, $\delta_{\mathrm{ref}}=0.15$ \\
Completion-target parameters & $\eta_{\mathrm{stop}}=0.70$, $F_{\mathrm{nom}}=0.72$ \\
Iterative deadline $(m_{\mathrm r},s_{\mathrm r},m_{\mathrm w},s_{\mathrm w})$ & $(2,1.8,3,1.25)$ \\
Open deadline $(m_{\mathrm r},s_{\mathrm r},m_{\mathrm w},s_{\mathrm w})$ & $(3,2.0,4,1.35)$ \\
Lateness attenuation $(\omega_{\mathrm r},\omega_{\mathrm w})$ & $(80,50)$ s$^{-1}$ \\
Iterative reward $(w_{\mathrm p},w_\ell,w_{\mathrm k},w_{\mathrm c})$ & $(20,4,0.5,100)$ \\
Open completion reward $w_{\mathrm o}$ & $10$ \\
Open lateness penalties $(\lambda_{\mathrm r},\lambda_{\mathrm w})$ & $(800,1200)$ s$^{-1}$ \\
\bottomrule
\end{tabular}
\end{table}

\begin{figure*}[t]
\centering
\includegraphics[width=\textwidth,trim=3pt 21pt 4pt 4.5pt,clip]{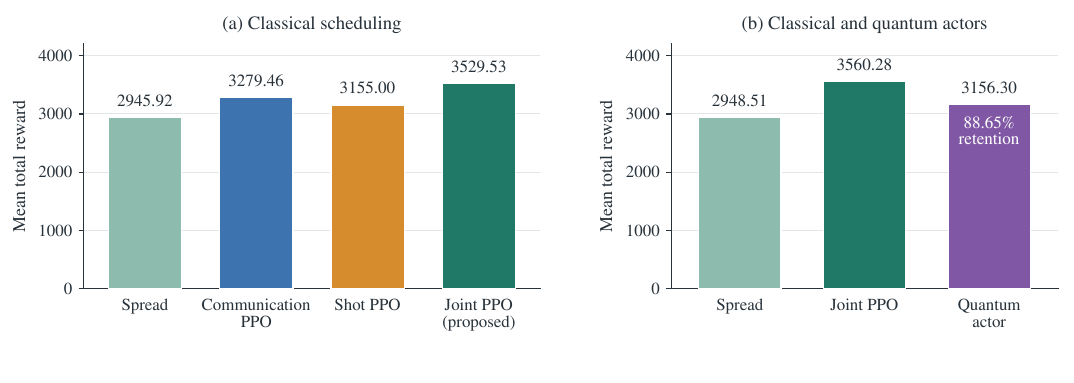}
\caption{Mean total reward. (a) Comparison of the classical scheduling
policies, averaged over 120 simulation runs. (b) Comparison of Joint PPO
and the quantum actor with the Spread baseline, averaged over 60
simulation runs.}
\label{fig:numerical-results}
\end{figure*}

All policies are evaluated under the same channel and workload settings.
Scheduling performance is measured by the average total reward, which
reflects workflow progress and completion as well as delay penalties.

Fig.~\ref{fig:numerical-results}(a) compares four scheduling policies to
evaluate the contributions of communication allocation and shot selection.
The \emph{Spread} baseline distributes subbands as evenly as possible among
QPUs ready for transmission and shares each directional power budget
equally among the served QPUs. It uses the reference shot count specified
for each task type. \emph{Communication PPO} adapts subband and power
allocation while retaining reference shots. \emph{Shot PPO} adapts shot
selection while retaining Spread communication allocation. \emph{Joint PPO},
the proposed classical scheduler, jointly adapts communication allocation
and shot selection.

\subsection{Scheduling Performance and Shot Selection}
\label{subsec:numerical-scheduling}

Joint PPO achieves the highest mean reward among the four policies, as
shown in Fig.~\ref{fig:numerical-results}(a). It increases the reward from
2945.92 under the Spread baseline to 3529.53, a 19.81\% improvement.
Communication PPO and Shot PPO achieve mean rewards of 3279.46 and 3155.00,
respectively, improving on Spread by 11.32\% and 7.10\%.

\begin{table}[!ht]
\centering
\caption{Classical scheduling performance. Completion counts are means per
one-second run; changes are relative to Spread.}
\label{tab:numerical-system}
\footnotesize
\renewcommand{\arraystretch}{1.12}
\setlength{\tabcolsep}{3pt}
\begin{tabular}{@{}p{0.46\columnwidth}rrr@{}}
\toprule
Metric & Spread & Joint PPO & Change \\
\midrule
Mean round end-to-end latency (ms) & 13.580 & 12.555 & $-7.55\%$ \\
Mean return latency (ms) & 4.692 & 3.730 & $-20.50\%$ \\
Completed workflows & 49.41 & 56.90 & $+15.16\%$ \\
Target-reached iterative workflows & 25.18 & 29.36 & $+16.58\%$ \\
Round deadline violation rate & $6.859\%$ & $4.806\%$ & $-29.94\%$ \\
Return deadline violation rate & $8.465\%$ & $5.814\%$ & $-31.32\%$ \\
\bottomrule
\end{tabular}
\end{table}

The reward gain accompanies lower latency and more completed workflows,
as shown in Table~\ref{tab:numerical-system}. Joint PPO reduces mean round
and return latency by 7.55\% and 20.50\%, respectively, while completing
15.16\% more workflows. More iterative workflows reach their targets, and
both deadline-violation rates decrease. Completion counts include finished
open workflows and target-reached iterative workflows, even when late.

\begin{table*}[t]
\centering
\caption{Shot-selection distribution of Joint PPO, based on completed
iterative rounds. Frequencies are percentages within each row; shot counts
and means are in thousands.}
\label{tab:numerical-shots}
\footnotesize
\renewcommand{\arraystretch}{1.12}
\setlength{\tabcolsep}{6pt}
\begin{tabular}{@{}lrrrrrrrrr@{}}
\toprule
Task type & 500 & 600 & 700 & 750 & 800 & 875 & 1000 & Rounds & Mean shots \\
\midrule
VQE & 1.27 & 2.31 & 6.87 & 7.05 & 12.40 & 14.98 & 55.13 & 10,092 & 902.69 \\
QAOA & 4.95 & 19.52 & 20.67 & 22.48 & 5.73 & 16.41 & 10.25 & 10,740 & 747.01 \\
QML & 83.05 & 13.92 & 1.51 & 0.65 & 0.41 & 0.25 & 0.20 & 4,891 & 521.75 \\
Sampling & 72.16 & 19.58 & 4.82 & 1.51 & 0.87 & 1.03 & 0.03 & 6,415 & 539.63 \\
\midrule
All tasks & 29.10 & 13.27 & 10.26 & 10.13 & 6.04 & 10.43 & 20.78 & 32,138 & 720.22 \\
\bottomrule
\end{tabular}
\end{table*}

Table~\ref{tab:numerical-shots} reports the shot-selection distribution of
Joint PPO across task types, based on 32,138 completed iterative rounds.
VQE selects one million shots in 55.13\% of its completed rounds, while QML
and Sampling select 500,000 shots in 83.05\% and 72.16\%, respectively. The
mean shot counts for VQE, QAOA, QML, and Sampling are 902.69, 747.01,
521.75, and 539.63 thousand, respectively, with an overall mean of
720.22 thousand.

The preference for higher shot counts in VQE is consistent with its
reference of one million shots in the measurement-quality model. For QML
and Sampling, 500,000 shots reaches their reference quality level, so larger
counts require sufficient quality gains to justify the additional execution
time and return traffic. QAOA makes greater use of intermediate counts
around its reference of 750,000 shots. The variation within each task type
further shows that Joint PPO selects the shot count adaptively according to
communication resource availability and workflow urgency.

\subsection{Quantum Actor Comparison and Parameter Compression}
\label{subsec:numerical-quantum}

\begin{table}[!ht]
\centering
\caption{Parameter counts of Joint PPO and the quantum actor model.}
\label{tab:numerical-parameters}
\footnotesize
\renewcommand{\arraystretch}{1.1}
\begin{tabular}{@{}lrr@{}}
\toprule
Component & Joint PPO & Quantum actor \\
\midrule
Classical actor weights & 230,545 & 0 \\
Quantum rotation angles & 0 & 676 \\
Actor total & 230,545 & 676 \\
Classical critic & 39,041 & 39,041 \\
Actor--critic total & 269,586 & 39,717 \\
\bottomrule
\end{tabular}
\end{table}

The quantum actor distilled from Joint PPO achieves a mean reward of
3156.30, retaining 88.65\% of
the 3560.28 achieved by Joint PPO, as shown in
Fig.~\ref{fig:numerical-results}(b). It also improves on the Spread baseline
reward of 2948.51 by 7.05\%. The quantum actor thus preserves most of the
scheduling reward of Joint PPO while still outperforming Spread.

Table~\ref{tab:numerical-parameters} compares the complete parameter counts.
The quantum actor uses 676 rotation angles, compared with the 230,545
actor parameters of Joint PPO. This is a 99.71\% reduction, to approximately
$1/341$ of the Joint PPO actor count. The separate classical critic contains
39,041 parameters in both models. Including this critic, the total count
decreases from 269,586 to 39,717, a reduction of 85.27\%. The 99.71\%
compression thus refers to the actor used for scheduling decisions.

\subsection{Robustness Tests}
\label{subsec:numerical-robustness}

\begin{figure}[t]
\centering
\includegraphics[width=\columnwidth]{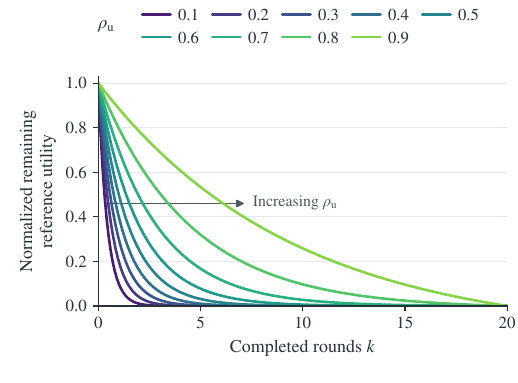}
\caption{Modeled normalized remaining reference utility for nine
progress-decay factors over 20 rounds.}
\label{fig:rho-convergence}
\end{figure}

Fig.~\ref{fig:rho-convergence} illustrates how $\rho_{\mathrm u}$ changes
the distribution of reference progress across rounds. Smaller values
concentrate more progress in earlier rounds. For this test, the round-progress
weights are normalized to preserve the total reference utility over the
allowed rounds and the completion target. Table~\ref{tab:numerical-rho}
shows that Joint PPO improves reward over the corresponding Spread baseline
by 14.59\%--64.07\% across the nine progress profiles. The generally larger
reward gains at smaller $\rho_{\mathrm u}$ suggest greater room for
improvement through joint communication allocation and shot selection.
Positive gains across all tested $\rho_{\mathrm u}$ values further support
the robustness of the proposed scheduling framework across different
progress profiles.

\begin{table}[t]
\centering
\caption{Joint PPO reward improvement over Spread under different
progress-decay factors.}
\label{tab:numerical-rho}
\footnotesize
\renewcommand{\arraystretch}{1.12}
\begin{tabular}{@{}cr@{}}
\toprule
$\rho_{\mathrm u}$ & Reward improvement (\%) \\
\midrule
0.10 & 64.07 \\
0.20 & 55.22 \\
0.30 & 48.84 \\
0.40 & 49.50 \\
0.50 & 37.56 \\
0.60 & 33.98 \\
0.70 & 26.75 \\
0.80 & 19.77 \\
0.90 & 14.59 \\
\bottomrule
\end{tabular}
\end{table}

\begin{figure}[!t]
\centering
\includegraphics[width=\columnwidth]{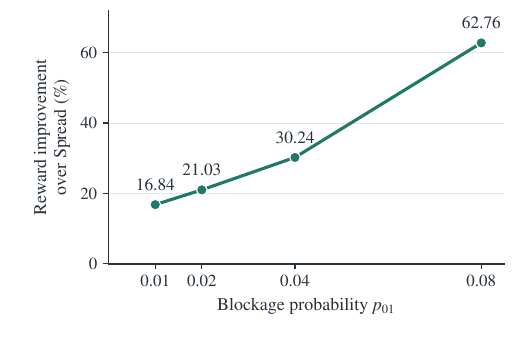}
\caption{Joint PPO reward improvement over Spread under increasing
channel blockage, with $p_{10}=0.15$.}
\label{fig:channel-stress}
\end{figure}

The channel-stress test increases $p_{01}$ from 0.01 to 0.08 while fixing
$p_{10}=0.15$, raising the stationary blocked fraction from 6.25\% to
34.78\%. Fig.~\ref{fig:channel-stress} shows that the relative reward gain
increases from 16.84\% to 62.76\%. Both policies receive lower absolute
rewards as blockage increases; the larger relative gain indicates that
coordinating communication resources and measurement demand becomes more
beneficial under the tested channel stress.

%% file: section_vi.tex
\section{Conclusion}
\label{sec:conclusion}

In this paper, we developed a workflow-aware framework for jointly
allocating THz communication resources and selecting measurement shots in
hybrid quantum--classical data centers. The model connects measurement
quality, quantum execution time, and return traffic to workflow progress
and completion. The PPO-based scheduler combines discrete subband and
shot decisions with continuous power allocation, and learns to balance
their effects on subsequent workflow stages. This allows communication
and measurement resources to be coordinated across multiple rounds under
changing channel and workload conditions. Numerical results show that
joint scheduling improves the average total reward by 19.81\% over the
Spread baseline with task-specific reference shots, with both decision
branches contributing to the gain.

We further distilled the trained classical PPO policy into a fully
quantum-parameterized actor. The quantum actor reduces the actor parameter
count from 230,545 to 676, a 99.71\% reduction, while retaining 88.65\% of
the classical policy's average total reward. The retained reward suggests
that parameterized quantum circuits can represent an effective coupled
scheduling policy with substantially fewer trainable parameters. These
findings highlight the potential of QNNs as compact representations of
coupled resource-allocation policies, with possible applications to
adaptive communication and computing resource management in hybrid
quantum--classical computing systems.

%% file: references.bib
@article{peruzzo2014vqe,
  author = {A. Peruzzo and J. McClean and P. Shadbolt and M.-H. Yung and X.-Q. Zhou and P. J. Love and A. Aspuru-Guzik and J. L. O'Brien},
  title = {{A variational eigenvalue solver on a photonic quantum processor}},
  journal = {Nature Communications},
  volume = {5},
  pages = {4213},
  year = {2014},
  doi = {10.1038/ncomms5213}
}

@article{mcclean2016theory,
  author = {J. R. McClean and J. Romero and R. Babbush and A. Aspuru-Guzik},
  title = {{The theory of variational hybrid quantum-classical algorithms}},
  journal = {New Journal of Physics},
  volume = {18},
  pages = {023023},
  year = {2016},
  doi = {10.1088/1367-2630/18/2/023023}
}

@article{havlicek2019supervised,
  author = {V. Havl{\'i}{\v c}ek and A. D. C{\'o}rcoles and K. Temme and A. W. Harrow and A. Kandala and J. M. Chow and J. M. Gambetta},
  title = {{Supervised learning with quantum-enhanced feature spaces}},
  journal = {Nature},
  volume = {567},
  pages = {209--212},
  year = {2019},
  doi = {10.1038/s41586-019-0980-2}
}

@article{mcardle2020quantum,
  author = {S. McArdle and S. Endo and A. Aspuru-Guzik and S. C. Benjamin and X. Yuan},
  title = {{Quantum computational chemistry}},
  journal = {Reviews of Modern Physics},
  volume = {92},
  pages = {015003},
  year = {2020},
  doi = {10.1103/RevModPhys.92.015003}
}

@article{cerezo2021vqa,
  author = {M. Cerezo and others},
  title = {{Variational quantum algorithms}},
  journal = {Nature Reviews Physics},
  volume = {3},
  pages = {625--644},
  year = {2021},
  doi = {10.1038/s42254-021-00348-9}
}

@article{cranganore2024workflows,
  author = {S. S. Cranganore and {De Maio}, Vincenzo and I. Brandic and E. Deelman},
  title = {{Paving the way to hybrid quantum--classical scientific workflows}},
  journal = {Future Generation Computer Systems},
  volume = {158},
  pages = {346--366},
  year = {2024},
  doi = {10.1016/j.future.2024.04.030}
}

@article{beck2024hpc,
  author = {T. Beck and others},
  title = {{Integrating quantum computing resources into scientific {HPC} ecosystems}},
  journal = {Future Generation Computer Systems},
  volume = {161},
  pages = {11--25},
  year = {2024},
  doi = {10.1016/j.future.2024.06.058}
}

@article{alexeev2024qcs,
  author = {Y. Alexeev and others},
  title = {{Quantum-centric supercomputing for materials science: A perspective on challenges and future directions}},
  journal = {Future Generation Computer Systems},
  volume = {160},
  pages = {666--710},
  year = {2024},
  doi = {10.1016/j.future.2024.04.060}
}

@article{rao2026performance,
  author = {P. Rao and others},
  title = {{Performance model for hybrid quantum-classical workflows}},
  journal = {arXiv preprint arXiv:2607.15426},
  year = {2026},
  url = {https://arxiv.org/abs/2607.15426}
}

@article{akyildiz2014teranets,
  author = {I. F. Akyildiz and J. M. Jornet and C. Han},
  title = {{TeraNets: Ultra-broadband communication networks in the terahertz band}},
  journal = {IEEE Wireless Communications},
  volume = {21},
  number = {4},
  pages = {130--135},
  year = {2014},
  doi = {10.1109/MWC.2014.6882305}
}

@article{han2022channels,
  author = {C. Han and Y. Wang and Y. Li and Y. Chen and N. A. Abbasi and T. K{\"u}rner and A. F. Molisch},
  title = {{Terahertz wireless channels: A holistic survey on measurement, modeling, and analysis}},
  journal = {IEEE Communications Surveys \& Tutorials},
  volume = {24},
  number = {3},
  pages = {1670--1707},
  year = {2022},
  doi = {10.1109/COMST.2022.3182539}
}

@article{sarieddeen2021signal,
  author = {H. Sarieddeen and M.-S. Alouini and T. Y. Al-Naffouri},
  title = {{An overview of signal processing techniques for terahertz communications}},
  journal = {Proceedings of the IEEE},
  volume = {109},
  number = {10},
  pages = {1628--1665},
  year = {2021}
}

@article{jiang2024review,
  author = {W. Jiang and others},
  title = {{Terahertz communications and sensing for {6G} and beyond: A comprehensive review}},
  journal = {IEEE Communications Surveys \& Tutorials},
  volume = {26},
  number = {4},
  pages = {2326--2381},
  year = {2024},
  doi = {10.1109/COMST.2024.3385908}
}

@article{jornet2011channel,
  author = {J. M. Jornet and I. F. Akyildiz},
  title = {{Channel modeling and capacity analysis for electromagnetic wireless nanonetworks in the terahertz band}},
  journal = {IEEE Transactions on Wireless Communications},
  volume = {10},
  number = {10},
  pages = {3211--3221},
  year = {2011}
}

@article{petrov2018lastmeter,
  author = {V. Petrov and J. Kokkoniemi and D. Moltchanov and J. Lehtom{\"a}ki and Y. Koucheryavy and M. Juntti},
  title = {{Last meter indoor terahertz wireless access: Performance insights and implementation roadmap}},
  journal = {IEEE Communications Magazine},
  volume = {56},
  number = {6},
  pages = {158--165},
  year = {2018},
  doi = {10.1109/MCOM.2018.1600300}
}

@inproceedings{ahearne2019datacenter,
  author = {S. Ahearne and others},
  title = {{Integrating {THz} wireless communication links in a data centre network}},
  booktitle = {Proc. IEEE 2nd 5G World Forum (5GWF)},
  pages = {393--398},
  year = {2019},
  doi = {10.1109/5GWF.2019.8911705}
}

@article{zhao2026datacenter,
  author = {W. Zhao and S. Abadal and G. Song and J. Jiang and C. Han},
  title = {{Terahertz wireless data center: Gaussian beam or Airy beam?}},
  journal = {IEEE Transactions on Wireless Communications},
  volume = {25},
  pages = {7922--7938},
  year = {2026},
  doi = {10.1109/TWC.2025.3634516}
}

@article{wang2025cryo,
  author = {J. Wang and others},
  title = {{A wireless terahertz cryogenic interconnect that minimizes heat-to-information transfer}},
  journal = {Nature Electronics},
  volume = {8},
  pages = {426--436},
  year = {2025},
  doi = {10.1038/s41928-025-01355-9}
}

@article{han2023molecular,
  author = {C. Han and W. Gao and N. Yang and J. M. Jornet},
  title = {{Molecular absorption effect: A double-edged sword of terahertz communications}},
  journal = {IEEE Wireless Communications},
  volume = {30},
  number = {4},
  pages = {140--146},
  year = {2023},
  doi = {10.1109/MWC.016.2100704}
}

@article{bahrani2026resource,
  author = {S. Bahrani and R. D. Oliveira and J. M. Parra-Ullauri and R. Wang and D. Simeonidou},
  title = {{Resource management and circuit scheduling for distributed quantum computing interconnect networks}},
  journal = {IEEE Journal on Selected Areas in Communications},
  volume = {44},
  pages = {5175--5189},
  year = {2026},
  doi = {10.1109/JSAC.2026.3706033}
}

@article{hu2024thzrl,
  author = {Z. Hu and C. Han and Y. Deng and X. Wang},
  title = {{Multi-task deep reinforcement learning for terahertz {NOMA} resource allocation with hybrid discrete and continuous actions}},
  journal = {IEEE Transactions on Vehicular Technology},
  volume = {73},
  number = {8},
  pages = {11647--11663},
  year = {2024},
  doi = {10.1109/TVT.2024.3381238}
}

@article{gonthier2022measurements,
  author = {J. F. Gonthier and M. D. Radin and C. Buda and E. J. Doskocil and C. M. Abuan and J. Romero},
  title = {{Measurements as a roadblock to near-term practical quantum advantage in chemistry: Resource analysis}},
  journal = {Physical Review Research},
  volume = {4},
  pages = {033154},
  year = {2022},
  doi = {10.1103/PhysRevResearch.4.033154}
}

@article{kubler2020adaptive,
  author = {J. M. K{\"u}bler and A. Arrasmith and L. Cincio and P. J. Coles},
  title = {{An adaptive optimizer for measurement-frugal variational algorithms}},
  journal = {Quantum},
  volume = {4},
  pages = {263},
  year = {2020},
  doi = {10.22331/q-2020-05-11-263}
}

@article{sweke2020sgd,
  author = {R. Sweke and F. Wilde and J. Meyer and M. Schuld and P. K. Faehrmann and B. Meynard-Piganeau and J. Eisert},
  title = {{Stochastic gradient descent for hybrid quantum-classical optimization}},
  journal = {Quantum},
  volume = {4},
  pages = {314},
  year = {2020},
  doi = {10.22331/q-2020-08-31-314}
}

@article{sung2020models,
  author = {K. J. Sung and J. Yao and M. P. Harrigan and N. C. Rubin and Z. Jiang and L. Lin and R. Babbush and J. R. McClean},
  title = {{Using models to improve optimizers for variational quantum algorithms}},
  journal = {Quantum Science and Technology},
  volume = {5},
  pages = {044008},
  year = {2020},
  doi = {10.1088/2058-9565/abb6d9}
}

@article{zhu2024shots,
  author = {L. Zhu and S. Liang and C. Yang and X. Li},
  title = {{Optimizing shot assignment in variational quantum eigensolver measurement}},
  journal = {Journal of Chemical Theory and Computation},
  volume = {20},
  number = {6},
  pages = {2390--2403},
  year = {2024},
  doi = {10.1021/acs.jctc.3c01113}
}

@article{ito2023latency,
  author = {K. Ito},
  title = {{Latency-aware adaptive shot allocation for run-time efficient variational quantum algorithms}},
  journal = {arXiv preprint arXiv:2302.04422},
  year = {2023},
  url = {https://arxiv.org/abs/2302.04422}
}

@article{schulman2017ppo,
  author = {J. Schulman and F. Wolski and P. Dhariwal and A. Radford and O. Klimov},
  title = {{Proximal policy optimization algorithms}},
  journal = {arXiv preprint arXiv:1707.06347},
  year = {2017},
  url = {https://arxiv.org/abs/1707.06347}
}

@article{benedetti2019pqc,
  author = {M. Benedetti and E. Lloyd and S. Sack and M. Fiorentini},
  title = {{Parameterized quantum circuits as machine learning models}},
  journal = {Quantum Science and Technology},
  volume = {4},
  number = {4},
  pages = {043001},
  year = {2019},
  doi = {10.1088/2058-9565/ab4eb5}
}

@article{kerr2010thermal,
  author = {A. R. Kerr and J. Randa},
  title = {Thermal noise and noise measurements---A 2010 update},
  journal = {IEEE Microwave Magazine},
  volume = {11},
  number = {6},
  pages = {40--52},
  year = {2010},
  doi = {10.1109/MMM.2010.937732}
}

@article{mariantoni2010planck,
  author = {M. Mariantoni and E. P. Menzel and F. Deppe and M. A. Araque Caballero and A. Baust and T. Niemczyk and E. Hoffmann and E. Solano and A. Marx and R. Gross},
  title = {{Planck} spectroscopy and the quantum noise of microwave beam splitters},
  journal = {Physical Review Letters},
  volume = {105},
  pages = {133601},
  year = {2010},
  doi = {10.1103/PhysRevLett.105.133601}
}

@article{han2026reconfigurable,
  author = {C. Han and M. Zhu and W. Zhao and Z. Yu and G. Huang and G. Wang and Z. Chen and W. Tong and W. Zhang},
  title = {When wires can't keep up: Reconfigurable {AI} data centers empowered by terahertz wireless communications},
  journal = {IEEE Wireless Communications},
  year = {2026},
  note = {Early Access},
  doi = {10.1109/MWC.2026.3704033}
}

@article{kandala2017hardware,
  author = {A. Kandala and A. Mezzacapo and K. Temme and M. Takita and M. Brink and J. M. Chow and J. M. Gambetta},
  title = {Hardware-efficient variational quantum eigensolver for small molecules and quantum magnets},
  journal = {Nature},
  volume = {549},
  pages = {242--246},
  year = {2017},
  doi = {10.1038/nature23879}
}

@article{farhi2014qaoa,
  author = {E. Farhi and J. Goldstone and S. Gutmann},
  title = {A quantum approximate optimization algorithm},
  journal = {arXiv preprint arXiv:1411.4028},
  year = {2014},
  url = {https://arxiv.org/abs/1411.4028}
}

@article{perezsalinas2020reupload,
  author = {A. P{\'e}rez-Salinas and A. Cervera-Lierta and E. Gil-Fuster and J. I. Latorre},
  title = {Data re-uploading for a universal quantum classifier},
  journal = {Quantum},
  volume = {4},
  pages = {226},
  year = {2020},
  doi = {10.22331/q-2020-02-06-226}
}

@article{liu2018born,
  author = {J.-G. Liu and L. Wang},
  title = {Differentiable learning of quantum circuit {Born} machines},
  journal = {Physical Review A},
  volume = {98},
  number = {6},
  pages = {062324},
  year = {2018},
  doi = {10.1103/PhysRevA.98.062324}
}

@article{quetschlich2023mqtbench,
  author = {N. Quetschlich and L. Burgholzer and R. Wille},
  title = {{MQT Bench}: Benchmarking software and design automation tools for quantum computing},
  journal = {Quantum},
  volume = {7},
  pages = {1062},
  year = {2023},
  doi = {10.22331/q-2023-07-20-1062}
}

@article{hoeffding1963probability,
  author = {W. Hoeffding},
  title = {Probability inequalities for sums of bounded random variables},
  journal = {Journal of the American Statistical Association},
  volume = {58},
  number = {301},
  pages = {13--30},
  year = {1963},
  doi = {10.1080/01621459.1963.10500830}
}

@article{preskill2018nisq,
  author = {J. Preskill},
  title = {Quantum computing in the {NISQ} era and beyond},
  journal = {Quantum},
  volume = {2},
  pages = {79},
  year = {2018},
  doi = {10.22331/q-2018-08-06-79}
}

@article{seelam2026reference,
  author = {Seetharami Seelam and Jerry M. Chow and Antonio C{\'o}rcoles and Sarah Sheldon and Tushar Mittal and Abhinav Kandala and Sean Dague and Ian Hincks and Hiroshi Horii and Blake Johnson and Michael Le and Hani Jamjoom and Jay M. Gambetta},
  title = {Reference architecture of a quantum-centric supercomputer},
  journal = {arXiv preprint arXiv:2603.10970},
  year = {2026},
  url = {https://arxiv.org/abs/2603.10970}
}

@inproceedings{ravi2021adaptive,
  author = {Gokul Subramanian Ravi and Kaitlin N. Smith and Prakash Murali and Frederic T. Chong},
  title = {Adaptive job and resource management for the growing quantum cloud},
  booktitle = {Proc. IEEE International Conference on Quantum Computing and Engineering (QCE)},
  pages = {301--312},
  year = {2021},
  doi = {10.1109/QCE52317.2021.00047}
}

@inproceedings{vaswani2017attention,
  author = {Ashish Vaswani and Noam Shazeer and Niki Parmar and Jakob Uszkoreit and Llion Jones and Aidan N. Gomez and Lukasz Kaiser and Illia Polosukhin},
  title = {Attention is all you need},
  booktitle = {Advances in Neural Information Processing Systems},
  volume = {30},
  year = {2017},
  url = {https://papers.nips.cc/paper/7181-attention-is-all-you-need}
}

@article{schulman2015gae,
  author = {John Schulman and Philipp Moritz and Sergey Levine and Michael I. Jordan and Pieter Abbeel},
  title = {High-dimensional continuous control using generalized advantage estimation},
  journal = {arXiv preprint arXiv:1506.02438},
  year = {2015},
  url = {https://arxiv.org/abs/1506.02438}
}

@article{hinton2015distilling,
  author = {Geoffrey Hinton and Oriol Vinyals and Jeff Dean},
  title = {Distilling the knowledge in a neural network},
  journal = {arXiv preprint arXiv:1503.02531},
  year = {2015},
  url = {https://arxiv.org/abs/1503.02531}
}

@article{cole2001coherent,
  author  = {Cole, B. E. and Williams, J. B. and King, B. T.
             and Sherwin, M. S. and Stanley, C. R.},
  title   = {Coherent manipulation of semiconductor quantum bits
             with terahertz radiation},
  journal = {Nature},
  volume  = {410},
  number  = {6824},
  pages   = {60--63},
  year    = {2001},
  month   = mar,
  doi     = {10.1038/35065032}
}

@article{sahbaz2024terahertz,
  author  = {Sahbaz, Furkan and Eckstein, James N.
             and Van Harlingen, Dale J. and Bogdanov, Simeon I.},
  title   = {Terahertz-mediated microwave-to-optical transduction},
  journal = {Physical Review A},
  volume  = {109},
  number  = {4},
  pages   = {042409},
  year    = {2024},
  month   = apr,
  doi     = {10.1103/PhysRevA.109.042409}
}
